\documentclass[hidelinks,onefignum,onetabnum]{siamart251216}
\usepackage{amsmath,amssymb,mathtools,bm,booktabs,array}
\usepackage[T1]{fontenc}
\usepackage{lmodern}
\usepackage{microtype}
\newsiamremark{remark}{Remark}
\newcommand{\RR}{R}
\newcommand{\cv}{C_V}
\newcommand{\id}{\mathrm{id}}
\newcommand{\res}{\mathrm{res}}

\headers{THERMODYNAMIC CONSISTENCY AND STRUCTURAL STABILITY}{W. Zhao}
\title{Thermodynamic Consistency and Structural Stability of Multicomponent Reactive Euler Equations with Non-Ideal Equations of State}
\author{Weifeng Zhao\thanks{Department of Applied Mathematics, University of Science and Technology Beijing, Beijing 100083, China (\email{wfzhao@ustb.edu.cn}).}}

\ifpdf\hypersetup{pdftitle={Thermodynamic Consistency and Structural Stability of Multicomponent Reactive Euler Equations with Non-Ideal Equations of State},pdfauthor={Weifeng Zhao}}\fi
\begin{document}
\maketitle
\begin{abstract}
In this work, we study multicomponent reactive Euler equations with non-ideal equations of state (EOSs) and general finite-rate reversible kinetics. For general non-ideal EOSs admitting a Helmholtz free energy, a necessary and sufficient criterion is formulated for strict convexity of the mathematical entropy in terms of the isochoric heat capacity and the Hessian of the Helmholtz free energy. Under this criterion and a De Donder-type relation for the reversible reaction source terms, we show that Yong's structural stability conditions for general hyperbolic balance laws are satisfied. These conditions provide a theoretical basis for the local existence of smooth solutions and the zero-relaxation limit. Moreover, we apply the general convexity criterion to representative non-ideal EOSs and derive simplified criteria for practical verification of entropy convexity. In particular, for an exponential Becker--Kistiakowsky--Wilson (BKW) EOS, we derive an exact scalar criterion for positive definiteness of the concentration Hessian and identify a unique critical concentration characterizing its loss of positive definiteness. Additionally, based on the De Donder-type relation, a statewise weighted logarithmic projection is proposed to reconstruct positive reversible fluxes according to the non-ideal affinities. Such a projection achieves thermodynamic consistency with minimal weighted logarithmic distortion and admits a unique explicit minimizer. Finally, the BKW convexity criterion is applied to published pentaerythritol tetranitrate (PETN) detonation-product data to verify strict entropy convexity for the specified gas-phase model at the reported Chapman–Jouguet (CJ) state.

\end{abstract}

\section{Introduction}

Multicomponent reactive Euler equations describe the coupling of compressible fluid motion and chemical reactions and arise in combustion, detonation, and other high-temperature reacting flows \cite{Williams1985,Giovangigli1999}. They form a system of hyperbolic balance laws consisting of conservation equations for total mass, momentum, and total energy, together with species equations involving chemical production terms. The evolution of the reacting mixture depends on both its thermodynamic properties and the chemical reactions among its constituent species. Consequently, the description of these properties and reactions plays a fundamental role in the modeling and mathematical analysis of multicomponent reactive flows.

To close the multicomponent reactive Euler equations, constitutive relations are required for both the thermodynamic properties of the mixture and the chemical reaction rates. The thermodynamic model specifies an equation of state (EOS) together with the associated caloric and compositional properties, whereas the kinetic model determines the chemical production rates. For ideal-gas mixtures, thermodynamic relations and mass-action kinetics provide a standard framework for combustion modeling \cite{Williams1985,Giovangigli1999}. For non-ideal mixtures, various EOSs have been developed to account for intermolecular interactions, including virial expansions and cubic models such as the Soave--Redlich--Kwong and Peng--Robinson equations \cite{MayerMayer1940,Soave1972,PengRobinson1976}. Correspondingly, chemical kinetic models for non-ideal mixtures have been developed to account for the effects of intermolecular interactions on reaction rates, often through chemical potentials and activities \cite{GiovangigliMatuszewski2013,Avanzini2021}. These models provide the constitutive closure needed to describe multicomponent reactive flows.

Although thermodynamic and kinetic models describe different aspects of a reacting mixture, their constitutive relations must satisfy appropriate compatibility requirements. In particular, a prescribed non-ideal pressure EOS does not by itself uniquely determine the composition-dependent Helmholtz free energy and hence does not uniquely specify the species chemical potentials or reaction affinities \cite{GiovangigliMatuszewski2012}. Moreover, reversible reaction rates prescribed independently of the selected thermodynamic potential need not be consistent with the corresponding chemical affinities, potentially leading to violations of the expected nonnegative chemical entropy production relation \cite{GiovangigliMatuszewski2013,Avanzini2021}. Such inconsistencies may affect the physical predictions of reactive-flow models. For example, inconsistent treatments of real-gas thermodynamics and chemical kinetics may lead to an underestimation of real-gas effects in high-pressure reactive-flow simulations \cite{Kogekar2018}. These considerations highlight the importance of compatibility between thermodynamic closures and chemical reaction kinetics in non-ideal reactive flows.

The compatibility between thermodynamic and kinetic models has been investigated from both physical and mathematical perspectives. Classical chemical thermodynamics established the concept of reaction affinity in terms of chemical potentials \cite{DeDonder1927}, while the thermodynamic foundations of non-ideal chemical reaction networks have been further investigated in \cite{Avanzini2021,Bauermann2022}. For multicomponent reactive fluids, previous studies have addressed thermodynamic constructions from non-ideal EOSs, chemical production rates, local symmetrization, and stability of equilibrium states \cite{GiovangigliMatuszewski2012,GiovangigliMatuszewski2013}. Related entropy-compatible formulations and partial-equilibrium reductions of multicomponent reacting flows have also been investigated \cite{GiovangigliMassot1998,GiovangigliMassot2004,GiovangigliEntropy2013}. Strictly convex entropies for particular reactive Euler formulations have been studied in \cite{Zhao2022,Zhao2023}. These works provide thermodynamic and mathematical foundations for the modeling and analysis of reacting mixtures.

In the present work, we aim to characterize the compatibility between thermodynamic closures and chemical reaction sources within the framework of hyperbolic balance laws. Multicomponent reactive Euler equations with finite-rate chemical kinetics belong to this class of systems, with chemical reactions represented by source terms. In this setting, Yong's structural stability conditions provide a natural mathematical framework for examining such compatibility \cite{Yong1999,Yong2002,Yong2008}. The essential feature of these conditions is the coupling of two structures through a common entropy function: the hyperbolic fluxes must admit a strictly convex entropy that symmetrizes the system, while the source terms must possess a compatible dissipative representation in the corresponding entropy variables. This coupling provides a mathematical characterization of the compatibility between thermodynamic closures and chemical reaction sources in terms of entropy and dissipation structures. Yong's structural stability conditions have been verified for various physical models, including chemical reaction systems, kinetic moment models, and radiation hydrodynamics \cite{Yong2012Chemical,HuangLiYong2020,MaYong2023}. Moreover, under appropriate additional assumptions, these conditions provide a basis for establishing local existence of smooth solutions and zero-relaxation limits \cite{Yong1999,Yong2002,YongJager2005}.

Specifically, for general non-ideal EOSs admitting a Helmholtz free-energy representation, we first establish a necessary and sufficient criterion for strict convexity of the mathematical entropy in terms of the isochoric heat capacity and the Hessian of the Helmholtz free energy with respect to species concentrations. Under this criterion and a De Donder-type affinity--rate-ratio relation for the reversible reaction source terms, we verify Yong's entropy-based structural stability conditions. These conditions provide a theoretical basis for the local existence of smooth solutions and the zero-relaxation limit \cite{Yong1999}. We then apply the general convexity criterion to representative non-ideal EOSs, including second-virial \cite{MayerMayer1940}, cubic \cite{RedlichKwong1949,Soave1972,PengRobinson1976}, and simplified Carnahan--Starling \cite{CarnahanStarling1969} models, and derive explicit criteria for practical verification. In particular, for an exponential Becker--Kistiakowsky--Wilson (BKW) EOS \cite{FriedSouers1996} with a specified Helmholtz free-energy representation, we exploit the rank-at-most-two structure of the non-ideal contribution to the concentration Hessian to reduce the positive-definiteness test for the full \(N\times N\) Hessian to an exact scalar inequality, regardless of the number of species $N$. Furthermore, we identify a unique finite critical concentration along each fixed-temperature, fixed-composition ray when the species covolume parameters are not all identical, which precisely characterizes the loss of concentration-Hessian positive definiteness.

On the other hand, based on the De Donder-type relation, we formulate a statewise weighted logarithmic projection that adjusts prescribed positive reversible reaction fluxes to the non-ideal affinities generated by the same Helmholtz free energy. The resulting constrained minimization problem admits a unique explicit positive solution, allowing thermodynamic consistency to be restored with minimal weighted logarithmic distortion of the prescribed fluxes. In particular, the correction preserves positivity, leaves already compatible fluxes unchanged, and respects reversal of reaction orientation, while ensuring the required affinity--rate-ratio relation and nonnegative chemical entropy production. Finally, using published pentaerythritol tetranitrate (PETN) detonation-product data \cite{NeronSaurel2024}, we apply the BKW convexity criterion to obtain a conditional certificate of strict entropy convexity for the specified gas-phase model at the reported Chapman--Jouguet (CJ) state. 

The results of this work provide a unified framework for verifying entropy convexity and establishing the compatibility between non-ideal thermodynamic closures and reversible chemical kinetics. In particular, the strict convexity of the mathematical entropy and the De Donder-type relation together ensure that Yong's structural stability conditions are satisfied. Moreover, the De Donder-type relation ensures consistency between detailed-balance equilibria and the equilibrium conditions determined by the chemical potentials, as well as nonnegative chemical entropy production.

The remainder of the paper is organized as follows. Section~\ref{sec2} establishes the entropy-Hessian criterion and verifies Yong's structural stability conditions. Section~\ref{sec3} analyzes the BKW Helmholtz completion and its critical concentration. Section~\ref{sec4} develops the weighted logarithmic projection for reversible reaction fluxes. Section~\ref{sec5} presents the PETN assessment. Section~\ref{sec6} concludes the paper. Additional concentration-Hessian criteria for representative non-ideal EOSs are provided in the supplementary material.

\section{Entropy convexity and Yong's structural stability conditions for  reactive Euler equations}
\label{sec2}

\subsection{Reactive Euler equations}
Consider the multicomponent reactive Euler equations
for a mixture of $N\geq 1$ species in $d\geq 1$
spatial dimensions:
\begin{align}\label{eq:euler}
 \partial_t\rho_i+\nabla\cdot(\rho_i u)
 &=\omega_i(U),\quad i=1,\ldots,N,\nonumber\\
 \partial_t m+\nabla\cdot(m\otimes u+pI_d)&=0,\\
 \partial_t E+\nabla\cdot((E+p)u)&=0.\nonumber
\end{align}
Here $\rho_i=W_i c_i$ is the partial mass density
of species $i$, where $W_i>0$ and $c_i>0$ denote
its molar mass and molar concentration, respectively.
The total mass density, total molar concentration,
and velocity are defined by
$\rho=\sum_{i=1}^N\rho_i$,
$n=\sum_{i=1}^N c_i$, and $u=m/\rho$,
respectively, where $m\in\mathbb{R}^d$ is
the momentum density.
Furthermore, $p$ denotes the pressure,
$E$ is the total energy density,
$I_d$ is the $d\times d$ identity matrix,
and $\omega_i(U)\in\mathbb{R}$ is the mass production rate
of species $i$ due to chemical reactions.
The conservative state vector $U$ is
\begin{equation}\label{eq:state}
 U=(\rho_1,\ldots,\rho_N,m,E)^T.
\end{equation}

To close the reactive Euler system, the pressure and the
other thermodynamic quantities must be specified
consistently. Here, we adopt the classical Helmholtz
free-energy formulation of thermodynamics, in which the
thermodynamic properties are derived from a single
thermodynamic potential
\cite{Callen1985,Bell2016,GiovangigliMatuszewski2013}.
Specifically, we prescribe a $C^3$ Helmholtz free-energy
density $f=f(T,c)$ on an open single-phase state domain,
where $T>0$ is the absolute temperature and
$c=(c_1,\ldots,c_N)^T$ is the vector of molar
concentrations. The associated thermodynamic
quantities are
\begin{equation}\label{eq:thermo}
s=-f_T,\qquad
e=f-Tf_T,\qquad
\mu_i=f_{c_i},\qquad
p=c^T f_c-f,\qquad
C_V=e_T=-Tf_{TT}.
\end{equation}
Here $s$ is the entropy density, $\mu_i$ is the molar chemical potential of species $i$, and $\cv$ is the heat capacity per unit volume at fixed composition. Subscripts on $f$ denote partial derivatives, with the other displayed independent variables held fixed. These thermodynamic relations yield the Gibbs relation
\begin{equation}\label{eq:gibbs}
 de=T\,ds+\sum_i\mu_i\,dc_i.
\end{equation}
%We assume $\cv>0$ whenever the caloric relation $e=e(T,c)$ is locally inverted. The mathematical entropy for the Euler system is $\eta(U)=-s(T(U),c(U))$.

We next describe the structure of the chemical reaction
source terms in the reactive Euler system. For $M$
reversible reactions, let
$V=(\nu_{ia})\in\mathbb{R}^{N\times M}$ denote the
stoichiometric matrix, where $\nu_{ia}>0$ and
$\nu_{ia}<0$ correspond to products and reactants,
respectively, in reaction $a$.
Let $W=(W_1,\ldots,W_N)^T$ be the vector of molar
masses. Mass conservation requires $W^T V=0$.
Denoting by $J(U)\in\mathbb{R}^M$ the vector of net
reaction-progress rates, the species mass production
vector is then given by
$\omega=\operatorname{diag}(W)VJ(U)$.
Consequently, the source term in \eqref{eq:euler} can be
expressed as
\begin{equation}\label{eq:source-matrix}
Q(U)=\mathcal{B}J(U),
\qquad
\mathcal{B}=
\begin{pmatrix}
\operatorname{diag}(W)V\\
0_{d\times M}\\
0_{1\times M}
\end{pmatrix}.
\end{equation}
The reaction source thus acts only on the species
equations, while preserving total mass, momentum,
and total energy. Moreover,
$r=\operatorname{rank}\mathcal{B}
=\operatorname{rank}V$
is the dimension of the reaction subspace,
which may be smaller than $M$ when the reactions
are stoichiometrically dependent.

%For $M$ reversible reactions, let $V=(\nu_{ia})\in\mathbb R^{N\times M}$ be the stoichiometric matrix, where $\nu_{ia}>0$ denotes a product and $\nu_{ia}<0$ a reactant in reaction $a$. Let $W=(W_1,\ldots,W_N)^T$ be the vector of molar masses and impose mass conservation, $W^TV=0$. If $J\in\mathbb R^M$ is the vector of net reaction-progress rates, then the species production vector is $\omega=\operatorname{diag}(W)VJ$. Define the constant source-injection matrix
%\begin{equation}\label{eq:B}
% \mathcal B=\begin{pmatrix}\operatorname{diag}(W)V\\0_{d\times M}\\0_{1\times M}\end{pmatrix},\qquad Q(U)=\mathcal B J(U).
%\end{equation}
%Thus the source acts only on the species equations, while mass, momentum, and total energy are conserved by the reaction source. The rank of $\mathcal B$ is $r=\operatorname{rank}V$, which may be smaller than $M$ when reactions are dependent.

\subsection{A general criterion on the EOS for strictly convex entropy}
The reactive Euler equations form a system of hyperbolic
balance laws. A strictly convex mathematical entropy is
an important structural property of such systems and
provides a basis for their symmetrization.
For the system \eqref{eq:euler}, we define the mathematical entropy as
\[
\eta(U)=-s(T(U),c(U)).
\]
A direct calculation shows that for smooth solutions the mathematical entropy satisfies the balance law
\begin{equation}\label{eq:entropy-balance}
\partial_t\eta(U)+\nabla\cdot\bigl(\eta(U)u\bigr)
=\frac{1}{T}\sum_{i=1}^N
\frac{\mu_i}{W_i}\omega_i(U)
=\frac{1}{T}\mu^TVJ(U).
\end{equation}
The right-hand side is nonpositive
under the entropy-dissipation condition
$\mu^T VJ\leq 0$, which will be
verified in Section~2.3 for reversible
reaction sources satisfying the
De Donder-type relation.
If we further show that $\eta(U)$ is a strictly convex function, then it is a strictly convex entropy function for \eqref{eq:euler}.

For symmetric matrices, $A\succ0$ and $A\succeq0$
denote positive definiteness and positive
semidefiniteness, respectively. To characterize the
strict convexity of $\eta$, consider a variation
$\delta U$ and write
$\delta c_i=\delta\rho_i/W_i$,
$\delta\rho=\sum_{i=1}^N\delta\rho_i$, and
\begin{equation}
\delta e_{\mathrm{lin}}
=\delta E-u\cdot\delta m
+\frac12|u|^2\delta\rho,
\qquad
h=f_c-Tf_{Tc}.
\end{equation}
 Then we have 

%Assume $C_V>0$, so that the caloric
%relation $e=e(T,c)$ can be locally inverted to determine
%the temperature.  Then we have

\begin{theorem}[Full entropy-Hessian criterion]\label{thm:entropy}
At any positive state with $\cv\neq 0$, the Hessian
of $\eta$ with respect to the conservative variables
satisfies
\begin{equation}\label{eq:hessian}
\begin{aligned}
(\delta U)^T D_U^2\eta(U)\,\delta U
=\frac{(\delta e_{\mathrm{lin}}-h^T\delta c)^2}
{T^2\cv} +\frac{\delta c^Tf_{cc}\delta c}{T}
+\frac{|\delta m-u\delta\rho|^2}{\rho T}
\end{aligned}
\end{equation}
for every variation $\delta U$.
Consequently, the entropy Hessian is positive definite
in the conservative variables if and only if
$\cv>0$ and $f_{cc}\succ0$.
\end{theorem}

\begin{proof}
From \eqref{eq:gibbs}, we have
\[
ds=\frac{1}{T}de-\frac{1}{T}\mu^Tdc.
\]
Since $de=\cv\,dT+h^Tdc$ and $\cv\neq0$,
the implicit function theorem allows us to locally
express $T$ as a function of $(e,c)$, with
\[
dT=\frac{de-h^Tdc}{\cv}.
\]
For $\eta=-s$, the differential with respect to
$(c,e)$ is
\[
d\eta=\frac{\mu^Tdc-de}{T}.
\]
Differentiating once more and using
$\mu=f_c$ and the expression for $dT$, we obtain
\[
\begin{aligned}
&\begin{pmatrix}\delta c\\ \delta e\end{pmatrix}^{T}
D_{(c,e)}^2\eta
\begin{pmatrix}\delta c\\ \delta e\end{pmatrix}
 =
\frac{(\delta e-h^T\delta c)^2}{T^2\cv}
+\frac{\delta c^Tf_{cc}\delta c}{T}.
\end{aligned}
\]
To express the Hessian in the conservative variables,
recall that
$
c_i=\frac{\rho_i}{W_i}, e=E-\frac{|m|^2}{2\rho}.
$
The first and second variations of $e$ are
\[
\delta e=\delta e_{\mathrm{lin}},
\qquad
(\delta U)^TD_U^2e\,\delta U
=-\frac{|\delta m-u\delta\rho|^2}{\rho}.
\]
Since $\partial_e\eta=-1/T$, the second-order
chain rule gives \eqref{eq:hessian}.
Finally, note that the transformation
$
\delta U\longmapsto
\bigl(\delta c,\,
\delta e_{\mathrm{lin}}-h^T\delta c,\,
\delta m-u\delta\rho\bigr)
$
is invertible. Since $T>0$ and $\rho>0$,
the quadratic form in \eqref{eq:hessian} is
positive definite if and only if
$\cv>0$ and $f_{cc}\succ0$.
\end{proof}

\begin{remark}
The entropy convexity conditions $C_V>0$ and
$f_{cc}\succ0$ in Theorem~\ref{thm:entropy}
have a direct thermodynamic interpretation:
they express local thermal stability and stability
with respect to independent concentration
perturbations, respectively.
Their equivalence to the positive definiteness
of the mathematical-entropy Hessian is consistent
with the thermodynamic stability and entropy-convexity
theory developed by Giovangigli and Matuszewski
\cite{GiovangigliMatuszewski2012,GiovangigliMatuszewski2013},
where equivalent stability conditions are formulated
in different thermodynamic variables.
Here, we provide an explicit Hessian identity
in the conservative variables for the Helmholtz
free-energy formulation, which serves as the
starting point for deriving verifiable stability
criteria for specific non-ideal EOSs in Section \ref{sec3}.
\end{remark}

\subsection{Yong's structural stability conditions}
We next examine whether the reactive Euler system
\eqref{eq:euler} satisfies Yong's structural stability
conditions, which characterize the compatibility between
hyperbolic transport and dissipative relaxation
\cite{Yong1999,Yong2008}.
The system can be written in the general form
\[
U_t+\sum_{j=1}^{d}\partial_{x_j}F_j(U)=Q(U),
\]
where $F_j$ are the Euler fluxes and $Q$ is the
chemical reaction source.
Yong's framework provides structural hypotheses
for the analysis of relaxation systems, including
local existence and zero-relaxation limits under
additional regularity and equilibrium assumptions.
Related entropy and dissipative structures for
reactive flows have been studied in
\cite{GiovangigliMassot1998,GiovangigliMassot2004,
Yong2004}.

In the entropy-based formulation of Yong
\cite{Yong2008}, the structural stability conditions
take the following form:
\begin{enumerate}
\item[\textup{(I)}]
There exists a strictly convex entropy
$\eta(U)$ such that
$D_U^2\eta(U)D_UF_j(U)$ is symmetric for
each $j=1,\ldots,d$.

\item[\textup{(II)}]
The source admits a factorization
\[
Q(U)=-L(U)\eta_U(U),
\qquad L(U)=L(U)^T\succeq0.
\]

\item[\textup{(III)}]
The null space $\ker L(U)$ is independent of $U$.
\end{enumerate}

For the present system, condition (I) follows from
the entropy--entropy flux compatibility relation
and the entropy-Hessian criterion
$C_V>0$ and $f_{cc}\succ0$ in Theorem~\ref{thm:entropy}.
The remaining task is to verify conditions
(II)--(III) for the chemical reaction source.
Unlike entropy convexity, these conditions
require an additional compatibility relation
between the reaction rates and the chemical
potentials derived from the prescribed
Helmholtz free energy.

For each reversible reaction $a$, let
$J_a^+>0$ and $J_a^->0$ denote the forward
and backward reaction rates, respectively,
with $J_a=J_a^+-J_a^-$.
We assume the De Donder-type
affinity--rate-ratio relation \cite{DeDonder1927}
\begin{equation}\label{eq:DB}
\log\frac{J_a^+}{J_a^-}
=-\frac{\nu_a^T\mu}{\RR T}.
\end{equation}
This relation connects the kinetic rate ratio
to the chemical affinity $-\nu_a^T\mu$ and
ensures that the reaction direction is
consistent with entropy production
\cite{DeDonder1927,Bauermann2022}.
%It is an additional kinetic assumption,
%not a consequence of the EOS alone.
To express the reaction source in a symmetric
dissipative form, introduce the logarithmic mean
\begin{equation}\label{eq:logmean}
\ell_a=
\begin{cases}
\dfrac{J_a^+-J_a^-}
{\log J_a^+-\log J_a^-},
& J_a^+\ne J_a^-,\\[2mm]
J_a^+,
& J_a^+=J_a^-.
\end{cases}
\end{equation}
Since $J_a^\pm>0$, we have $\ell_a>0$.
Moreover, the Gibbs identity \eqref{eq:gibbs},
together with the mass-conservation condition
$W^TV=0$, gives
\[
\mathcal B^T\eta_U=\frac{V^T\mu}{T}.
\]
These identities lead to the satisfaction of Yong's structural stability conditions.

\begin{theorem}[Yong's structural stability conditions]
\label{thm:yong}
Let $\mathcal D$ be an open single-phase state domain
on which the thermodynamic closure and the reversible
reaction rates are sufficiently smooth.
Assume that $C_V>0$, $f_{cc}\succ0$, and
\eqref{eq:DB} hold throughout $\mathcal D$.
Then the reactive Euler system \eqref{eq:euler}
satisfies Yong's structural stability conditions (I)--(III) on $\mathcal D$.
\end{theorem}

\begin{proof}
By Theorem~\ref{thm:entropy}, the entropy Hessian
$H(U):=D_U^2\eta(U)$ is positive definite.
The entropy--entropy flux compatibility relation
implies that $H(U)D_UF_j(U)$ is symmetric for
each $j=1,\ldots,d$. Hence condition (I) holds.

By the definition of the logarithmic mean and
the De Donder-type relation \eqref{eq:DB},
\[
J_a
=\ell_a\log\frac{J_a^+}{J_a^-}
=-\frac{\ell_a}{\RR T}\nu_a^T\mu.
\]
Together with
$\mathcal B^T\eta_U=V^T\mu/T$, this yields
\begin{equation}\label{eq:onsager}
Q(U)=-L(U)\eta_U(U),
\qquad
L(U)=\mathcal B
\operatorname{diag}\left(
\frac{\ell_1}{\RR},\ldots,
\frac{\ell_M}{\RR}
\right)\mathcal B^T.
\end{equation}
Since $\ell_a>0$, we have
\[
L(U)=L(U)^T\succeq0,
\qquad
\ker L(U)=\ker\mathcal B^T,
\qquad
\operatorname{rank}L(U)=r.
\]
Thus conditions (II) and (III) hold throughout
$\mathcal D$.

%Now let $U_*$ be an interior detailed-balance
%equilibrium. By \eqref{eq:DB},
%\[
%V^T\mu(U_*)=0,
%\qquad
%\mathcal B^T\eta_U(U_*)=0.
%\]
%Differentiating \eqref{eq:onsager}, the term
%involving $D_UL$ vanishes at $U_*$ because
%$L=\mathcal B\Lambda\mathcal B^T$ with
%$\Lambda=\operatorname{diag}(\ell_a/\RR)$
%and $\mathcal B^T\eta_U(U_*)=0$.
%Consequently,
%\begin{equation}\label{eq:linQ}
%DQ(U_*)=-L_*H_*,
%\qquad
%L_*=L(U_*),\quad
%H_*=D_U^2\eta(U_*)\succ0.
%\end{equation}
%The matrix $DQ(U_*)$ is similar to
%$-H_*^{1/2}L_*H_*^{1/2}$, which is symmetric
%negative semidefinite of rank $r$.
%Hence $DQ(U_*)$ is diagonalizable over
%$\mathbb R$, with exactly $r$ strictly
%negative eigenvalues and $N+d+1-r$
%zero eigenvalues, counted with multiplicity.
%In particular, it admits an invertible
%change of variables that separates the
%conserved and dissipative modes.
%
%Furthermore,
%\begin{equation}\label{eq:yong-dissipation}
%H_*DQ(U_*)+DQ(U_*)^TH_*
%=-2H_*L_*H_*\preceq0.
%\end{equation}
%The kernel of the dissipation matrix agrees
%with $\ker DQ(U_*)$, and the dissipation is
%strict on its complementary subspace.
%This establishes the stated equilibrium
%linearized properties.
\end{proof}

\begin{remark}
The entropy-based conditions verified in
Theorem~\ref{thm:yong} imply the structural stability
conditions of Yong~\cite{Yong1999} at interior
equilibrium states. In particular, the positive-definite
entropy Hessian symmetrizes the Euler flux Jacobians,
while the linearized reaction source admits the required
dissipative block structure. The resulting
symmetric-hyperbolic structure ensures the local
existence and uniqueness of classical solutions
for sufficiently regular initial data in the
admissible state domain.
Moreover, for fast chemical reactions, the reactive Euler equations \eqref{eq:euler} can be written
as a hyperbolic relaxation system
\[
U_t+\sum_{j=1}^d\partial_{x_j}F_j(U)
=\frac{1}{\varepsilon}Q(U),
\qquad \varepsilon>0,
\]
where $\varepsilon$ represents the reaction relaxation
time scale. The verified structural stability conditions
provide the key structural hypotheses for applying
Yong's singular perturbation theory \cite{Yong1999}.
Under the additional assumptions of that theory,
including the existence of sufficiently smooth solutions
to the reduced equilibrium system and appropriate
initial-data compatibility, one can establish the
existence of classical solutions on a time interval
independent of sufficiently small $\varepsilon$
and justify the zero-relaxation limit as
$\varepsilon\to0$.
\end{remark}

\begin{remark}
\label{rem:de-donder}
The De Donder-type relation \eqref{eq:DB}
imposes an additional kinetic compatibility
condition between the forward and backward
reaction rates and the chemical potentials
determined by the EOS; it does not follow
from the EOS alone. In particular, this
relation ensures that detailed-balance
equilibria agree with the thermodynamic
equilibrium conditions determined by the
chemical potentials, and that the reaction
rates are consistent with the corresponding
thermodynamic driving forces, yielding
nonnegative chemical entropy production.
Together with a consistent energy closure
derived from the same Helmholtz free energy,
these properties establish the physical
compatibility between the thermodynamic
and kinetic models.
From the perspective of microscopic
reversibility and detailed balance,
Bauermann et al.~\cite{Bauermann2022}
explicitly formulated an equivalent
forward-to-backward rate-ratio relation
for chemical reactions in coexisting phases.
The chemical-potential-based Marcelin-type
kinetics employed by Giovangigli and
Matuszewski~\cite{GiovangigliMatuszewski2013}
provide a particular class of reversible
kinetics satisfying this De Donder-type
relation.

%The De Donder-type relation \eqref{eq:DB}
%imposes an additional kinetic compatibility
%condition between the forward and backward
%reaction rates and the chemical potentials
%determined by the EOS; it does not follow
%from the EOS alone. From the perspective of
%microscopic reversibility and detailed balance,
%Bauermann et al.~\cite{Bauermann2022}
%explicitly formulated an equivalent
%forward-to-backward rate-ratio relation
%for chemical reactions in coexisting phases.
%The chemical-potential-based Marcelin-type
%kinetics employed by Giovangigli and
%Matuszewski~\cite{GiovangigliMatuszewski2013}
%provide a particular class of reversible
%kinetics satisfying this De Donder-type
%relation. 
%In particular,
%\eqref{eq:DB} imposes a stronger kinetic
%constraint than nonnegative entropy production
%alone.
\end{remark}

\section{Entropy convexity criteria for specific non-ideal EOSs}
\label{sec3}

The general entropy-Hessian criterion established
in Section \ref{sec2} reduces the verification of entropy
convexity to two thermodynamic conditions:
$C_V>0$ and $f_{cc}\succ0$.
For a given non-ideal EOS, the main challenge is
to translate these conditions into explicit and
verifiable criteria in terms of the corresponding
Helmholtz free energy and its parameters.
We first formulate a common Helmholtz-based criterion and then
focus on the exponential BKW EOS, for which an exact scalar
convexity test and a unique critical concentration can be established.
Additional representative EOSs are treated in the supplementary material.
The heat-capacity condition is examined separately. 

%Throughout, the analysis is based
%on thermodynamically consistent Helmholtz
%free-energy formulations, since a pressure
%relation alone does not uniquely determine
%the caloric and composition-dependent
%properties required for entropy convexity.

\subsection{General convexity criteria for Helmholtz-based EOSs}

We first establish a general criterion based on
the decomposition of the Helmholtz free energy
into ideal-mixture and residual contributions.
This formulation provides a common starting
point for analyzing the composition Hessian
of different non-ideal EOSs.

The standard ideal-mixture Helmholtz free-energy density is given by \cite{Giovangigli1999}
\begin{equation}\label{eq:ideal}
f_{\id}(T,c)
=\RR T\sum_{i=1}^N
c_i\bigl(\log(c_i/c^\circ)-1\bigr)
+\sum_i c_i\phi_i(T),
\end{equation}
where $\RR$ denotes the universal gas constant, $c^\circ>0$ is a fixed reference
concentration and $\phi_i(T)$ denotes
the pure-species molar Helmholtz free-energy
contribution, with molar isochoric heat capacity
$C_{V,i}^{\id}=-T\phi_i''(T)$. Note that
$f_{\id,cc}=\RR T D$, where
$D=\operatorname{diag}(1/c_i)$, and
\begin{equation}\label{eq:cvideal}
C_{V,\id}
=-T f_{\id,TT}
=-T\sum_{i=1}^N c_i\phi_i''(T).
\end{equation}
The Helmholtz free-energy density of a non-ideal
mixture can then be written as
$f=f_{\id}+f_{\res}$, where $f_{\res}$
denotes the residual contribution accounting
for non-ideal interactions.
The positive definiteness of the entropy Hessian is therefore
equivalent to the following two inequalities:
\begin{equation}\label{eq:universal}
C_{V,\id}-T f_{\res,TT}>0,
\qquad
\RR T D+f_{\res,cc}\succ0.
\end{equation}
%Equivalently, the second inequality can
%be expressed as
%\[
%\lambda_{\min}\left(
%(\RR T)^{-1}D^{-1/2}
%f_{\res,cc}D^{-1/2}
%\right)>-1.
%\]

\begin{proposition}[Residual-Hessian convexity criteria]
\label{prop:residual-norm}
Let $f=f_{\id}+f_{\res}$ be a $C^2$
Helmholtz free-energy closure satisfying
$C_{V,\id}-Tf_{\res,TT}>0$.
If
\begin{equation}\label{eq:residual-norm}
\left\|
D^{-1/2}f_{\res,cc}D^{-1/2}
\right\|_2<\RR T,
\end{equation}
then the mathematical-entropy Hessian is
positive definite. More generally, the
necessary-and-sufficient condition for
$f_{cc}\succ0$ is
\begin{equation}\label{eq:residual-exact}
\lambda_{\min}\left(
D^{-1/2}f_{\res,cc}D^{-1/2}
\right)>-\RR T.
\end{equation}
\end{proposition}

\begin{proof}
The congruence transformation
\[
D^{-1/2}f_{cc}D^{-1/2}
=\RR T I+
D^{-1/2}f_{\res,cc}D^{-1/2}
\]
gives the exact criterion
\eqref{eq:residual-exact}.
Since the residual Hessian is symmetric,
the spectral norm condition
\eqref{eq:residual-norm} is sufficient
to ensure $f_{cc}\succ0$.
Combining this with the heat-capacity
assumption and Theorem~\ref{thm:entropy}
completes the proof.
\end{proof}

%\begin{remark}
%The residual-Hessian criteria apply to
%any sufficiently smooth Helmholtz
%free-energy closure, including models based on
%statistical associating fluid theory
%(SAFT)~\cite{Chapman1989}, for which the required
%derivatives can be evaluated. They provide computable
%tests for entropy convexity, but do not
%imply a universal analytic stability
%domain for all SAFT parameterizations.
%\end{remark}

\subsection{BKW EOS}\label{sec:bkw-main}

We now apply the above general entropy convexity criterion to the
Becker--Kistiakowsky--Wilson (BKW) EOS, which is widely used to describe gaseous
detonation products
\cite{FriedSouers1996,NeronSaurel2024}.
The pressure law is given by
\begin{equation}\label{eq:bkwp}
p=\RR Tn(1+Xe^{\beta X}),\qquad
X=a(T)^Tc,\quad \beta>0,
\end{equation}
where $a(T)=(a_1(T),\ldots,a_N(T))^T$
is the vector of temperature-dependent
species covolume parameters, with $a_i(T)>0$ for all $i$.
Following \cite{FriedSouers1996, NeronSaurel2024}, we take
\begin{equation}\label{eq:a}
a_i(T)=\frac{\kappa k_i}{(T+\theta)^\alpha},
\qquad \alpha,\kappa,\theta,k_i>0.
\end{equation}
A Helmholtz free-energy representation consistent
with the BKW pressure law \eqref{eq:bkwp} can be
obtained using the thermodynamic relation
$p=c^Tf_c-f$.
Integrating the residual pressure at fixed
temperature and composition, with the residual
molar Helmholtz free energy vanishing in the
dilute-gas limit, yields
\begin{equation}\label{eq:bkwf}
f(T,c)=f_{\id}(T,c)
+\frac{\RR Tn}{\beta}(e^{\beta X}-1).
\end{equation}
As shown below, the resulting residual internal
energy agrees with the corresponding BKW caloric
relation reported in \cite{NeronSaurel2024}.

For the free energy \eqref{eq:bkwf}, the corresponding chemical potentials are
\begin{equation}\label{eq:mu}
\mu_i=f_{c_i} =\mu_i^{\id}
+\RR T\left[
\frac{e^{\beta X}-1}{\beta}
+na_i e^{\beta X}
\right],
\end{equation}
where $\mu_i^{\id} :=\partial f_{\id}/\partial c_i$.
%Note that the BKW pressure law alone does not
%uniquely determine the Helmholtz free energy.
%Indeed, adding a smooth function homogeneous
%of degree one in $c$ leaves the pressure
%relation $p=c^Tf_c-f$ unchanged, but may
%alter the chemical potentials and $f_{cc}$.
%The subsequent analysis therefore concerns
%the specific free-energy representation
%\eqref{eq:bkwf}.
%
The residual internal-energy density associated
with \eqref{eq:bkwf} is obtained from
$e=f-Tf_T$ at fixed species concentrations.
Writing $f_{\res}=f-f_{\id}$, we obtain
\begin{equation}\label{eq:energy}
e_{\res}
=f_{\res}-T(f_{\res})_T
=-\RR T^2n e^{\beta X}X_T,
\end{equation}
where the subscript $T$ denotes differentiation
with respect to temperature at fixed $c$.
For the parameterization \eqref{eq:a},
\[
X_T=-\frac{\alpha X}{T+\theta},
\]
and hence
\begin{equation}\label{eq:energy2}
e_{\res}
=\frac{\alpha\RR T^2nXe^{\beta X}}{T+\theta}.
\end{equation}
Dividing by the mass density $\rho$ gives
the corresponding specific residual internal energy,
\[
\frac{e_{\res}}{\rho}
=\frac{\alpha R_sT^2Xe^{\beta X}}{T+\theta},
\qquad
R_s=\frac{\RR n}{\rho}.
\]
This expression agrees with the residual caloric
relation for the BKW gas phase reported in
\cite[Sec.~2.1]{NeronSaurel2024}, after accounting
for the different energy normalizations.

The isochoric heat capacity per unit volume is
defined by
\[
\cv=\left(\frac{\partial e}{\partial T}\right)_c,
\qquad
C_{V,\id}
=\left(\frac{\partial e_{\id}}{\partial T}\right)_c.
\]
Differentiating \eqref{eq:energy} with respect
to temperature gives
\begin{equation}\label{eq:cvgen}
\cv=C_{V,\id}
-\RR Tn e^{\beta X}
\left(2X_T+TX_{TT}+T\beta X_T^2\right).
\end{equation}
For \eqref{eq:a}, we further have
\[
X_{TT}
=\frac{\alpha(\alpha+1)X}{(T+\theta)^2}.
\]
Substituting the expressions for $X_T$ and
$X_{TT}$ into \eqref{eq:cvgen} yields
\begin{equation}\label{eq:cvfull}
\cv=C_{V,\id}
+\frac{\RR Tn\alpha Xe^{\beta X}}{(T+\theta)^2}
\left[(1-\alpha)T+2\theta-\alpha\beta TX\right].
\end{equation}
In particular, for $\alpha=1/2$,
\begin{equation}\label{eq:cvhalf}
\cv=C_{V,\id}
+\frac{\RR TnXe^{\beta X}}{4(T+\theta)^2}
\left[T+4\theta-\beta TX\right].
\end{equation}
Consequently, $C_{V,\id}>0$ and
$X\le (T+4\theta)/(\beta T)$
provide a sufficient condition for $\cv>0$.

\subsubsection{Exact scalar composition-Hessian criterion}

We now examine the Hessian of the Helmholtz
free energy with respect to the species
concentrations. Let
$D=\operatorname{diag}(1/c_1,\ldots,1/c_N)$
and $Y=\sum_i a_i^2c_i$.
Differentiating \eqref{eq:mu} at fixed
temperature yields
\begin{equation}\label{eq:bkwhess}
\frac{f_{cc}}{\RR T}
=D+e^{\beta X}(\mathbf1 a^T+a\mathbf1^T)
+n\beta e^{\beta X}aa^T,
\end{equation}
where $(f_{cc})_{ij}=\partial\mu_i/\partial c_j$
and $\mathbf1=(1,\ldots,1)^T$.

\begin{theorem}[Scalar criterion for BKW EOS]
\label{thm:bkw}
For the free energy \eqref{eq:bkwf}, assume
$T>0$, $c_i>0$, $a_i>0$, and $\beta>0$.
Define a scalar
\begin{equation}\label{eq:Delta}
\Delta
=1+2Xe^{\beta X}
+n\beta Ye^{\beta X}
-e^{2\beta X}(nY-X^2).
\end{equation}
Then
\begin{equation}\label{eq:iff}
f_{cc}\succ0
\quad\Longleftrightarrow\quad
\Delta>0.
\end{equation}
\end{theorem}

\begin{proof}
Set $C=D^{-1}=\operatorname{diag}(c_i)$
and introduce
\[
A_2=[\mathbf1,a],\qquad
K_2=
\begin{pmatrix}
0&e^{\beta X}\\
e^{\beta X}&n\beta e^{\beta X}
\end{pmatrix}.
\]
Then \eqref{eq:bkwhess} can be written as
\[
\frac{f_{cc}}{\RR T}
=D+A_2K_2A_2^T,
\]
which exhibits the non-ideal contribution
as a rank-at-most-two perturbation of $D$.

Since $D\succ0$, a congruence transformation
shows that $f_{cc}\succ0$ if and only if
\[
I_N+UK_2U^T\succ0,
\qquad U=C^{1/2}A_2.
\]
Moreover,
\[
G_2=U^TU=A_2^TCA_2
=\begin{pmatrix}
n&X\\
X&Y
\end{pmatrix}\succeq0.
\]

By Sylvester's determinant identity,
for any $t\in\mathbb R$,
\[
\begin{aligned}
\det(I_N+tUK_2U^T)
&=\det(I_2+tK_2U^TU)\\
&=\det(I_2+tK_2G_2)\\
&=\det(I_2+tG_2^{1/2}K_2G_2^{1/2}).
\end{aligned}
\]
It follows that the two symmetric matrices
$UK_2U^T$ and $G_2^{1/2}K_2G_2^{1/2}$
have the same nonzero eigenvalues,
counting multiplicities, and hence
\[
I_N+UK_2U^T\succ0
\quad\Longleftrightarrow\quad
I_2+G_2^{1/2}K_2G_2^{1/2}\succ0.
\]

By the cyclic property of the trace, the reduced matrix
$I_2+G_2^{1/2}K_2G_2^{1/2}$ has trace
\[
2+\operatorname{tr}(K_2G_2)
=2+2Xe^{\beta X}
+n\beta Ye^{\beta X}>0.
\]
Using the identity
$\det(I_2+B)=1+\operatorname{tr}(B)+\det(B)$
for any $2\times2$ matrix $B$, we obtain
\[
\begin{aligned}
&\det(I_2+G_2^{1/2}K_2G_2^{1/2})\\
&\quad
=1+\operatorname{tr}(K_2G_2)
+\det(K_2)\det(G_2)\\
&\quad
=1+2Xe^{\beta X}
+n\beta Ye^{\beta X}
-e^{2\beta X}(nY-X^2)\\
&\quad=\Delta.
\end{aligned}
\]
Since a symmetric $2\times2$ matrix
with positive trace is positive definite
if and only if its determinant is positive,
we conclude that $f_{cc}\succ0$
if and only if $\Delta>0$.
\end{proof}

\begin{remark}
Theorem~\ref{thm:bkw} reduces the positive
definiteness of the full $N\times N$
species-concentration Hessian, where $N$
is the number of species, to that of a
$2\times2$ symmetric matrix, owing to
the rank-at-most-two structure of the
non-ideal contribution. The positivity
of the trace further reduces this
matrix condition to the single algebraic
inequality $\Delta>0$, independently
of the number of species.
Moreover,
\[
nY-X^2
=n\sum_i c_i\left(a_i-\frac{X}{n}\right)^2
\ge0,
\]
which measures the dispersion of the
species covolume parameters and determines
the negative contribution to \eqref{eq:Delta}.

%The criterion applies to the specific
%Helmholtz free energy \eqref{eq:bkwf},
%since the BKW pressure law alone does
%not uniquely determine the free energy.
\end{remark}

\subsubsection{Unique critical concentration}

The scalar criterion derived above allows us
to characterize the loss of concentration
convexity along a fixed-composition ray.
Fix $T>0$ and a composition vector
$x=(x_1,\ldots,x_N)^T$ with $x_i>0$ and
$\sum_i x_i=1$. Along the ray $c=nx$,
the temperature-dependent parameters
$a_i=a_i(T)>0$ and $\beta>0$ are fixed,
while the total molar concentration $n$
varies. Define
\begin{equation}\label{eq:moments}
\bar a=\sum_i x_i a_i,\qquad
m_2=\sum_i x_i a_i^2,\qquad
\sigma_a^2=m_2-\bar a^2\ge0.
\end{equation}
Substituting $X=n\bar a$ and $Y=nm_2$
into \eqref{eq:Delta} gives
\begin{equation}\label{eq:Phi}
\Delta=\Phi(n)
:=1+2n\bar a e^{\beta n\bar a}
+\beta n^2m_2e^{\beta n\bar a}
-n^2\sigma_a^2e^{2\beta n\bar a}.
\end{equation}

\begin{theorem}[Unique critical concentration for BKW EOS]
\label{thm:threshold}
If $\sigma_a^2=0$, then $f_{cc}\succ0$
for every $n>0$. If $\sigma_a^2>0$,
there exists a unique critical molar
concentration $n_{\mathrm{crit}}(T,x)>0$
such that
\begin{equation}\label{eq:threshold}
f_{cc}\succ0
\quad\Longleftrightarrow\quad
0<n<n_{\mathrm{crit}}(T,x).
\end{equation}
At $n=n_{\mathrm{crit}}$, $f_{cc}$
has exactly one zero eigenvalue,
while for $n>n_{\mathrm{crit}}$,
it has exactly one negative eigenvalue.
\end{theorem}

\begin{proof}
If $\sigma_a^2=0$, the positivity of
the mole fractions implies that
$a_i=\bar a$ for all $i$, so that
$m_2=\bar a^2$. Consequently,
\[
\Phi(n)
=1+2n\bar a e^{\beta n\bar a}
+\beta n^2\bar a^2e^{\beta n\bar a}>0
\]
for every $n>0$.

Suppose now that $\sigma_a^2>0$.
Set $\lambda=\beta\bar a>0$ and
define
\[
\begin{aligned}
F(n)
=\frac{\Phi(n)}{n^2e^{2\lambda n}}
=\frac{e^{-2\lambda n}}{n^2}
+\frac{2\bar a e^{-\lambda n}}{n}
+\beta m_2e^{-\lambda n}
-\sigma_a^2.
\end{aligned}
\]
Direct differentiation yields
\[
\begin{aligned}
F'(n)
=-\frac{2e^{-2\lambda n}(1+\lambda n)}{n^3}
-\frac{2\bar a e^{-\lambda n}(1+\lambda n)}{n^2}
-\beta m_2\lambda e^{-\lambda n}<0.
\end{aligned}
\]
Moreover,
\[
\lim_{n\downarrow0}F(n)=+\infty,
\qquad
\lim_{n\to\infty}F(n)=-\sigma_a^2<0.
\]
Thus, $F$ has a unique zero
$n_{\mathrm{crit}}>0$, with
$F(n)>0$ precisely when
$0<n<n_{\mathrm{crit}}$.
Since $\Phi(n)$ and $F(n)$ have
the same sign, \eqref{eq:threshold}
follows from Theorem~\ref{thm:bkw}.

Finally, the reduced symmetric matrix
in the proof of Theorem~\ref{thm:bkw}
has strictly positive trace and
determinant $\Phi(n)$. It therefore
has exactly one zero eigenvalue
at $n=n_{\mathrm{crit}}$ and exactly
one negative eigenvalue for
$n>n_{\mathrm{crit}}$.
The same inertia properties hold
for $f_{cc}$ by the rank-two reduction.
\end{proof}

\begin{remark}
Together, Theorems~\ref{thm:bkw}
and~\ref{thm:threshold} provide
an exact characterization of the
concentration-convexity region of
the BKW Helmholtz free energy.
In particular, along each fixed-temperature,
fixed-composition ray, strict convexity
either holds for all positive concentrations
or is lost at a unique finite threshold,
depending on whether the species
covolume parameters are identical.
This characterization concerns the
positive definiteness of $f_{cc}$.
Strict convexity of the mathematical
entropy additionally requires
$\cv>0$ and does not, by itself,
establish stability against macroscopic
phase separation or the validity of
a multiphase closure.
\end{remark}

%Define the critical value
%\[
%X_{\mathrm{crit}}(T,x)
%=\bar a\,n_{\mathrm{crit}}(T,x)
%\]
%when $\sigma_a^2>0$, and set
%$X_{\mathrm{crit}}=+\infty$ when
%$\sigma_a^2=0$.
%The compressibility factor is
%\[
%Z=\frac{p}{\RR Tn}
%=1+Xe^{\beta X}.
%\]
%Since
%\[
%\frac{dZ}{dX}
%=e^{\beta X}(1+\beta X)>0,
%\]
%the concentration-convexity criterion
%can equivalently be expressed as
%$Z<Z_{\mathrm{crit}}$, where
%\[
%Z_{\mathrm{crit}}
%=1+X_{\mathrm{crit}}e^{\beta X_{\mathrm{crit}}},
%\]
%with $Z_{\mathrm{crit}}=+\infty$
%when $\sigma_a^2=0$.
%
%Under the parameterization \eqref{eq:a},
%the relative variance
%$r=\sigma_a^2/\bar a^2$ is independent
%of temperature. Expressing
%\eqref{eq:Phi} in terms of
%$X=n\bar a$ shows that
%$X_{\mathrm{crit}}$, and hence
%$Z_{\mathrm{crit}}$, depends only
%on the composition, the relative
%species parameters $k_i$, and $\beta$,
%but not on the common temperature-dependent
%factor in $a_i(T)$.

We now combine the concentration-convexity
criterion with the positivity condition
for the isochoric heat capacity to obtain
an explicit sufficient condition for
strict convexity of the mathematical entropy.
For convenience, define
$X_{\mathrm{crit}}=\bar a n_{\mathrm{crit}}$
when $\sigma_a^2>0$, and set
$X_{\mathrm{crit}}=+\infty$ otherwise.

\begin{corollary}[Strict entropy-convexity criterion for BKW EOS]
\label{cor:joint}
Suppose that $\alpha=1/2$ and
$C_{V,\id}>0$. Then the mathematical
entropy $\eta$ is strictly convex
in the conservative variables $U$
whenever
\[
0<X<
\min\left\{
X_{\mathrm{crit}},
\frac{T+4\theta}{\beta T}
\right\}.
\]
\end{corollary}

\begin{proof}
The condition $X<X_{\mathrm{crit}}$
implies $f_{cc}\succ0$ by
Theorem~\ref{thm:threshold}, while
$X<(T+4\theta)/(\beta T)$
implies $\cv>0$ by \eqref{eq:cvhalf}.
The result follows from
Theorem~\ref{thm:entropy}.
\end{proof}

The general criterion for strict convexity of the mathematical
entropy in Theorem~\ref{thm:entropy}, expressed in terms of
the isochoric heat capacity and the Hessian of the Helmholtz
free energy, also applies to other representative non-ideal
EOSs. The second-virial and cubic EOSs, including an exact
low-rank reduction for the attraction contribution in cubic
EOSs, are analyzed in Sections~S1--S3 of the supplementary
material. A further concentration-Hessian criterion for a
simplified Carnahan--Starling hard-sphere model is given
in Section~S4 of the supplementary material.

\section{Statewise weighted logarithmic projection of reversible kinetics}
\label{sec4}

%The preceding sections establish the
%conditions for strict convexity of the
%mathematical entropy and the dissipative
%structure of reversible reaction sources
%satisfying the De Donder-type
%affinity--rate-ratio relation.
%In reactive-flow modeling, a kinetic
%mechanism developed using one
%thermodynamic description may be coupled
%with a different, non-ideal EOS.
%The prescribed reaction fluxes then need
%not be consistent with the chemical
%potentials of the target EOS.
%This issue has practical consequences:
%in high-pressure shock-tube simulations,
%Kogekar et al.~\cite{Kogekar2018} found
%that including real-gas effects in the
%EOS without a thermodynamically consistent
%treatment of chemical kinetics
%substantially underestimated the predicted
%real-gas effects under the conditions
%investigated.
%Related thermodynamic formulations of
%non-ideal reaction kinetics emphasize
%the role of species interactions and
%chemical potentials
%\cite{GiovangigliMatuszewski2012,GiovangigliMatuszewski2013,Avanzini2021}.
%
%When prescribed positive forward and
%reverse fluxes do not satisfy the
%De Donder-type affinity--rate-ratio
%relation determined by the target
%Helmholtz free energy, their ratio must
%be adjusted to enforce that relation.
%The target ratio, however, does not
%uniquely determine the individual fluxes.
%We therefore consider a statewise
%weighted logarithmic minimum-change
%correction that selects a unique positive
%flux pair satisfying the target relation
%while minimizing its weighted logarithmic
%deviation from the reference pair.

In reactive-flow modeling, the forward
and reverse reaction fluxes in the
chemical source terms may be prescribed
using a thermodynamic description
different from that of the non-ideal EOS
employed in the governing equations. 
The resulting thermodynamic inconsistency
may lead to an underestimation of
real-gas effects in high-pressure
reactive-flow simulations
\cite{Kogekar2018}.
To restore thermodynamic consistency
between the prescribed kinetics and
the target non-ideal EOS, we introduce
a statewise weighted logarithmic
minimum-change correction of arbitrary
positive reference fluxes. The correction
selects a unique positive flux pair
satisfying the De Donder-type relation determined
by the target Helmholtz free energy.

Let $f(T,c)$ be a thermodynamically
consistent Helmholtz free energy, and
let $\mu=\partial_c f$ denote the
corresponding chemical-potential vector.
Consider $M$ reversible reactions with
stoichiometric matrix
$V=(\nu_1,\ldots,\nu_M)$.
Let $p_a,q_a>0$ be prescribed reference
forward and reverse fluxes, without
assuming that their ratios are compatible
with any reference free energy.
Define the dimensionless log-ratio mismatch
\[
h_a=\log\frac{p_a}{q_a}
+\frac{\nu_a^T\mu}{\RR T},
\qquad a=1,\ldots,M.
\]
The target De Donder-type relation requires
\[
\log\frac{P_a}{Q_a}
=-\frac{\nu_a^T\mu}{\RR T}.
\]
Consequently, the corrected fluxes $P_a$ and $Q_a$ must satisfy
\[
\log\frac{P_a}{p_a}
-\log\frac{Q_a}{q_a}=-h_a.
\]
This constraint specifies the change in the
logarithmic flux ratio but leaves the
individual positive fluxes undetermined.
We select them by minimizing a weighted
quadratic deviation in logarithmic flux
coordinates at each thermodynamic state.

A useful special case occurs when the
reference fluxes are themselves compatible
with a reference Helmholtz free energy
$f_0$ with chemical potentials $\mu^0$:
\begin{equation}\label{eq:weighted-reference}
\log\frac{p_a}{q_a}
=-\frac{\nu_a^T\mu^0}{\RR T},
\qquad a=1,\ldots,M.
\end{equation}
In this case, the general mismatch reduces to
\[
h=\frac{V^T(\mu-\mu^0)}{\RR T}.
\]
%In particular, choosing the ideal Helmholtz
%part of a non-ideal EOS as $f_0$ recovers
%the residual-affinity correction used in
%Section~\ref{sec:bkw-kinetics}.

\begin{theorem}[Unique weighted logarithmic minimum-change correction]
\label{thm:weighted}
Let $w_a^+,w_a^->0$ for
$a=1,\ldots,M$.
The constrained minimization problem
\begin{equation}\label{eq:weighted-problem}
\begin{aligned}
\min_{P_a,Q_a>0}\quad&
\frac12\sum_{a=1}^M
\left[
w_a^+\left(\log\frac{P_a}{p_a}\right)^2
+w_a^-\left(\log\frac{Q_a}{q_a}\right)^2
\right],\\
\text{subject to}\quad&
\log\frac{P_a}{Q_a}
=-\frac{\nu_a^T\mu}{\RR T},
\qquad a=1,\ldots,M,
\end{aligned}
\end{equation}
admits the unique minimizer
\begin{equation}\label{eq:weighted-solution}
P_a=p_a e^{-\vartheta_a h_a},
\qquad
Q_a=q_a e^{(1-\vartheta_a)h_a},
\qquad
\vartheta_a=\frac{w_a^-}{w_a^++w_a^-}.
\end{equation}
The minimum value is
\[
\frac12\sum_{a=1}^M
\frac{w_a^+w_a^-}{w_a^++w_a^-}h_a^2.
\]
\end{theorem}

\begin{proof}
Introduce the logarithmic variables
\[
x_a=\log\frac{P_a}{p_a},
\qquad
y_a=\log\frac{Q_a}{q_a}.
\]
Since $p_a,q_a>0$, this change
of variables is a bijection
from the positive flux pairs
to $\mathbb R^2$.
By the definition of $h_a$,
the constraint becomes
\[
x_a-y_a=-h_a.
\]
The minimization problem separates
into $M$ independent problems.
For each reaction, substituting
$y_a=x_a+h_a$ gives
\[
\min_{x_a\in\mathbb R}
\frac12\left[
w_a^+x_a^2+
w_a^-(x_a+h_a)^2
\right].
\]
The second derivative of the
objective is $w_a^++w_a^->0$,
so the objective is strictly convex.
Its first-order optimality condition is
\[
(w_a^++w_a^-)x_a+w_a^-h_a=0.
\]
Consequently,
\[
x_a=-\frac{w_a^-}{w_a^++w_a^-}h_a,
\qquad
y_a=\frac{w_a^+}{w_a^++w_a^-}h_a.
\]
Exponentiation yields
\eqref{eq:weighted-solution}.
Substituting the minimizer into
the objective gives
\[
\frac12
\frac{w_a^+w_a^-}{w_a^++w_a^-}h_a^2
\]
for each reaction.
Summation completes the proof.
\end{proof}

%The correction preserves positivity
%and recovers the reference fluxes
%when no affinity correction is
%required. It also has a consistent
%transformation under reversal of
%reaction orientation.

\begin{proposition}[Positivity, smooth dependence,
and orientation covariance]
\label{prop:weighted-robustness}
The corrected fluxes defined by
\eqref{eq:weighted-solution} have the
following properties:
\begin{enumerate}
\item \emph{Positivity and reference recovery.}
For every $a$, $P_a>0$ and $Q_a>0$.
Moreover, if $h_a=0$, then
$P_a=p_a$ and $Q_a=q_a$.

\item \emph{Smooth dependence.}
If the reference fluxes, chemical potentials,
and positive weights depend smoothly on
the thermodynamic state, then so do the
corrected fluxes.

\item \emph{Orientation covariance.}
Reversing the orientation of reaction $a$
and simultaneously interchanging its
forward and reverse reference fluxes
and weights interchanges $P_a$ and $Q_a$.
Consequently, the corresponding species
source contribution is unchanged.
\end{enumerate}
\end{proposition}

\begin{proof}
The first two properties follow directly
from the explicit formula
\eqref{eq:weighted-solution}.
For the third property, reverse the
orientation of reaction $a$ by setting
\[
\nu_a'=-\nu_a,\qquad
p_a'=q_a,\qquad q_a'=p_a,
\]
and
\[
(w_a^+)'=w_a^-,
\qquad
(w_a^-)'=w_a^+.
\]
By the definition of the affinity mismatch,
$h_a'=-h_a$. Moreover,
\[
\vartheta_a'
=\frac{(w_a^-)'}{(w_a^+)'+(w_a^-)'}
=1-\vartheta_a.
\]
Hence, \eqref{eq:weighted-solution} gives
\[
P_a'
=q_a e^{(1-\vartheta_a)h_a}
=Q_a,
\qquad
Q_a'
=p_a e^{-\vartheta_a h_a}
=P_a.
\]
It follows that
\[
\nu_a'(P_a'-Q_a')
=\nu_a(P_a-Q_a),
\]
which proves the orientation covariance.
\end{proof}

\begin{proposition}[Entropy production and
stoichiometric-cycle compatibility]
\label{prop:weighted-cycles}
The corrected fluxes
\eqref{eq:weighted-solution} yield
a nonnegative chemical entropy
production rate:
\begin{equation}\label{eq:weighted-dissipation}
\sigma_{\mathrm{chem}}
:=-\frac{\mu^TV(P-Q)}{T}
=\RR\sum_{a=1}^M
(P_a-Q_a)\log\frac{P_a}{Q_a}
\ge 0.
\end{equation}
Equality holds if and only if
$P_a=Q_a$ for every reaction.
Moreover, the corrected logarithmic
flux-ratio vector
\[
\ell=
\left(\log\frac{P_a}{Q_a}\right)_{a=1}^M
=-\frac{V^T\mu}{\RR T}
\]
satisfies the stoichiometric-cycle
identities
\[
\xi^T\ell=0,
\qquad \forall\,\xi\in\ker V.
\]
%These identities hold even when
%the prescribed reference flux ratios
%do not satisfy them.
\end{proposition}

\begin{proof}
By \eqref{eq:weighted-solution}
and the definition of $h_a$,
\[
\log\frac{P_a}{Q_a}
=\log\frac{p_a}{q_a}-h_a
=-\frac{\nu_a^T\mu}{\RR T}.
\]
Consequently,
\[
-\frac{\mu^TV(P-Q)}{T}
=\RR\sum_{a=1}^M
(P_a-Q_a)\log\frac{P_a}{Q_a}
\ge 0,
\]
where the inequality follows from
the monotonicity of the logarithm,
with equality precisely when
$P_a=Q_a$ for all $a$.
Finally, $\ell=-V^T\mu/(\RR T)$
implies $\xi^T\ell=0$ whenever
$V\xi=0$, independently of the
reference flux ratios.
\end{proof}

\section{Application to PETN detonation-product data}
\label{sec5}

In this section, we apply the BKW entropy-convexity criterion
 to published Chapman--Jouguet (CJ) data for
pentaerythritol tetranitrate (PETN) detonation products
\cite{NeronSaurel2024}.
Our objective is to assess the strict convexity of the
mathematical entropy for the specified BKW gas-phase
Helmholtz closure at the reported CJ state.
Since the detonation products contain condensed carbon,
the mixture density does not directly determine the
gas-phase concentration. We therefore derive a bound
on the gas-phase concentration from the reported mixture
data and compare it with the critical threshold obtained
in Section~\ref{sec3}. We also verify the heat-capacity
condition required for strict entropy convexity.

The input data from \cite[Tables~1, 2, 6, 7]{NeronSaurel2024},
including the BKWC parameters, ideal-gas caloric coefficients,
PETN product composition, and CJ-state quantities, are
summarized in Table~\ref{tab:input}.
The gas composition was computed using Cheetah/BKWC and
subsequently employed in the BKW--CC calculations.
We consistently use the CJ detonation velocity, pressure,
and temperature predicted by the BKW--CC model.
The numerical values are subject to rounding in the source
tables. The listed gas mass fractions sum to approximately
$0.977$, with the remaining product mass attributed primarily
to condensed carbon.

\begin{table}[ht]
\centering
\caption{Published PETN detonation-product composition,
CJ-state data, and BKWC parameters used in the gas-phase
entropy-convexity assessment
\cite[Tables~1, 2, 6, 7]{NeronSaurel2024}.
The gas-species mass fractions refer to the total product mass;
condensed carbon is excluded when computing gas-phase mole fractions.}
\label{tab:input}
\small
\begin{tabular}{lrrrr}
\toprule
\multicolumn{5}{l}{\textit{A. Gas-phase composition and species parameters}}\\
\midrule
Species & $\mathrm{CO_2}$ & $\mathrm{H_2O}$ & $\mathrm{N_2}$ & $\mathrm{CO}$\\
\midrule
Mass fraction, $y_i$ & 0.500 & 0.228 & 0.177 & 0.072\\
Molar mass, $W_i$ ($\mathrm{g\,mol^{-1}}$) & 44 & 18 & 28 & 28\\
BKWC covolume index, $k_i$ & 511 & 188 & 374 & 372\\
\midrule
\multicolumn{5}{l}{\textit{B. Detonation state and BKWC model parameters}}\\
\midrule
\multicolumn{3}{l}{Initial density, $\rho_0$ ($\mathrm{kg\,m^{-3}}$)}
& \multicolumn{2}{r}{1760}\\
\multicolumn{3}{l}{Detonation velocity, $D$ ($\mathrm{m\,s^{-1}}$)}
& \multicolumn{2}{r}{8497}\\
\multicolumn{3}{l}{CJ pressure, $p_{\mathrm{CJ}}$ ($\mathrm{GPa}$)}
& \multicolumn{2}{r}{28.92}\\
\multicolumn{3}{l}{CJ temperature, $T_{\mathrm{CJ}}$ ($\mathrm{K}$)}
& \multicolumn{2}{r}{4342}\\
\multicolumn{3}{l}{BKWC parameter, $\alpha$}
& \multicolumn{2}{r}{0.5}\\
\multicolumn{3}{l}{BKWC parameter, $\beta$}
& \multicolumn{2}{r}{0.403}\\
\multicolumn{3}{l}{BKWC parameter, $\kappa$ ($\mathrm{m^3 K^\alpha mol^{-1}}$)}
& \multicolumn{2}{r}{$10.86\times10^{-6}$}\\
\multicolumn{3}{l}{BKWC temperature parameter, $\theta$ ($\mathrm{K}$)}
& \multicolumn{2}{r}{5441}\\
\multicolumn{3}{l}{Condensed-carbon mass fraction}
& \multicolumn{2}{r}{0.022}\\
\bottomrule
\end{tabular}
\end{table}

To evaluate the BKW convexity criterion, define the gas-phase
mole fractions by
\begin{equation}\label{eq:xpetn}
x_i=\frac{y_i/W_i}{\sum_{j\in\mathrm{gas}}y_j/W_j}.
\end{equation}
Using Table~\ref{tab:input}, we obtain
\begin{equation}\label{eq:petnx}
x=(0.34515631,\ 0.38473423,\ 0.19200552,\ 0.07810394).
\end{equation}
Since $a_i(T)$ in \eqref{eq:a} is a common positive multiple
of $k_i$, the relative variance is
\begin{equation}\label{eq:rpetn}
r=\frac{\sum_i x_i k_i^2}{(\sum_i x_i k_i)^2}-1
=0.15705517\ldots.
\end{equation}
Let $y=\beta X$. Rewriting \eqref{eq:Phi} in terms of $r$
gives the dimensionless criterion
\begin{equation}\label{eq:psi}
\Psi(y)=1+\frac{2y}{\beta}e^y
+\frac{(1+r)y^2}{\beta}e^y
-\frac{ry^2}{\beta^2}e^{2y}>0.
\end{equation}
By Theorem~\ref{thm:threshold}, $\Psi$ has a unique positive
root. Solving the scalar equation with the value of $r$
in \eqref{eq:rpetn} gives
\begin{equation}\label{eq:critpetn}
y_{\rm crit}=1.77703437\ldots,\quad
X_{\rm crit}=4.40951456\ldots,\quad
Z_{\rm crit}=27.07035840\ldots.
\end{equation}

We next estimate the gas-phase concentration at the reported
CJ state. Assuming that the initial pressure is negligible
compared with the CJ pressure, the one-dimensional mass and
momentum Rankine--Hugoniot relations for an initially
stationary material give
\begin{equation}\label{eq:RH}
\frac1{\rho_{\rm CJ}}
=\frac1{\rho_0}
-\frac{p_{\rm CJ}-p_0}{\rho_0^2D^2}.
\end{equation}
With $p_0\simeq0$ and the data in Table~\ref{tab:input},
this yields
\begin{equation}\label{eq:rhocj}
\rho_{\rm CJ}
=2278.58449\ldots\ \mathrm{kg\,m^{-3}}.
\end{equation}

Let $V$ denote the total gas--solid volume and $V_g$ the
volume occupied by gas. Since condensed carbon has
nonnegative volume, $0<V_g\le V$. Thus, with $N_g$
denoting the number of gas moles,
\begin{equation}\label{eq:ngbound}
n_g=\frac{N_g}{V_g}
\ge\frac{N_g}{V}
=\rho_{\rm CJ}\sum_{i\in\mathrm{gas}}\frac{y_i}{W_i}
=75018.20\ldots\ \mathrm{mol\,m^{-3}},
\end{equation}
where $W_i$ are expressed in $\mathrm{kg\,mol^{-1}}$.
Since the gas and condensed phases share the reported
equilibrium pressure and temperature in the BKW--CC
calculation, the gas-phase compressibility factor satisfies
\begin{equation}\label{eq:Zbound}
Z_g=\frac{p_{\rm CJ}}{n_g\RR T_{\rm CJ}}
\le\frac{p_{\rm CJ}}{(75018.20\ldots)\RR T_{\rm CJ}}
=10.678436\ldots < 27.07035840\ldots = Z_{\rm crit}.
\end{equation}
By the strict monotonicity of $Z(X)$,
we obtain $X_g<X_{\rm crit}$, and hence
$f_{cc}\succ0$ by Theorem~\ref{thm:threshold}.
Moreover, numerical inversion of
$Z=1+Xe^{\beta X}$ gives
\begin{equation}\label{eq:Xbound}
X_g\le 2.948983\ldots
<4.40951456\ldots=X_{\rm crit}.
\end{equation}

It remains to verify the heat-capacity condition.
For the specified BKWC choice $\alpha=1/2$,
the sufficient bound \eqref{eq:cvhalf} applies.
At $T_{\rm CJ}=4342\ \mathrm K$,
\begin{equation}\label{eq:cvboundpetn}
\frac{T_{\rm CJ}+4\theta}{\beta T_{\rm CJ}}
=14.919198\ldots
>2.948983\ldots\ge X_g.
\end{equation}
Therefore, the residual contribution to $\cv$ is strictly
positive. The ideal-gas energy fit in
\cite[Table~2]{NeronSaurel2024} has the form
$e_i^{\rm id}(T)=a_iT^2+b_iT+d_i$ per mole,
so its molar constant-volume heat capacity is
$C_{V,i}^{\rm id}(T)=2a_iT+b_i$.
At $T=4342\,\mathrm K$, the tabulated coefficients give
approximately $56.23$, $51.10$, $29.74$, and
$29.80\,\mathrm{J\,mol^{-1}K^{-1}}$ for
$\mathrm{CO_2}$, $\mathrm{H_2O}$, $\mathrm{N_2}$,
and $\mathrm{CO}$, respectively. All are positive,
and hence $C_{V,\id}=\sum_i c_i C_{V,i}^{\rm id}>0$.
Consequently, $\cv>0$.

Thus, both $f_{cc}\succ0$ and $\cv>0$ hold for the
specified BKW gas-phase Helmholtz closure at the
reported PETN CJ state. By Theorem~\ref{thm:entropy},
the mathematical entropy of the corresponding
gas-phase multicomponent Euler subsystem is strictly
convex at this state, under the stated model and
input-data assumptions.

This example illustrates the practical utility of the
critical-threshold criterion. Although direct evaluation
of the concentration Hessian is straightforward when
the gas-phase state is fully known, the reported mixture
data do not specify the gas-phase volume. Nevertheless,
the resulting upper bound on the gas-phase compressibility
factor, together with the critical threshold, allows us
to establish positive definiteness without determining
the gas-phase volume.

%This assessment does not establish
%structural stability of the full two-phase BKW--CC model
%or verify a De Donder-type relation for its chemical
%relaxation source terms.

%This conclusion concerns only the gas-phase Helmholtz closure. It
%does not establish stability of the complete gas--solid BKW--CC
%system, nor does it verify the De Donder-type relation for the
%empirical reaction source used in the published detonation
%calculation. The input values are rounded as reported in the source;
%a rigorous interval certificate would require bounds on the
%underlying unrounded data.

\section{Conclusions and remarks}
\label{sec6}

In this paper, we have studied multicomponent reactive Euler equations with non-ideal equations of state and general finite-rate reversible kinetics. For general non-ideal EOSs admitting a Helmholtz free-energy representation, we establish a general criterion for strict convexity of the mathematical entropy. Together with a De Donder-type affinity--rate-ratio relation for the reversible reaction sources, this criterion ensures that Yong's structural stability conditions are satisfied, providing the structural basis for local-existence and zero-relaxation results under the corresponding additional assumptions.

We further derive explicit concentration-Hessian criteria for representative non-ideal EOSs. In particular, for an exponential BKW EOS, we obtain an exact scalar criterion and identify a unique critical concentration characterizing the loss of concentration-Hessian positive definiteness. Based on the De Donder-type relation, we also develop a statewise weighted logarithmic projection that admits a unique explicit positive minimizer and adjusts prescribed reversible fluxes with minimal weighted logarithmic distortion. Finally, using published PETN detonation-product data, we obtain a conditional certificate of strict entropy convexity for the specified BKW gas-phase model at the reported CJ state.

These results provide a unified framework for verifying entropy convexity and establishing the compatibility between non-ideal thermodynamic closures and reversible chemical kinetics within Yong's structural stability framework. The common Helmholtz free energy connects the mathematical entropy structure with the chemical affinities governing reversible reactions, providing a consistent basis for the analysis and construction of non-ideal reactive Euler systems. The conclusions depend on the specified Helmholtz free-energy representation, and the PETN application is restricted to the gas-phase model. Extensions to more general thermodynamic closures and coupled multiphase systems remain for future investigation.

\section*{Declaration of AI-Assisted Tools}

AI-assisted tools were used to assist with language editing,
manuscript organization, and the examination of mathematical
derivations and proofs. All mathematical results, proofs,
numerical calculations, and references have been independently
verified by the authors. The authors assume responsibility
for all content.


\begin{thebibliography}{99}

\bibitem{Callen1985}
H. B. Callen,
\emph{Thermodynamics and an Introduction to Thermostatistics},
2nd ed., John Wiley \& Sons, New York, 1985.

\bibitem{Bell2016}
I. H. Bell and A. J\"ager,
\emph{Helmholtz energy transformations of common cubic equations of state for use with pure fluids and mixtures},
Journal of Research of the National Institute of Standards and Technology
\textbf{121} (2016), 238--263.
\href{https://doi.org/10.6028/jres.121.011}{doi:10.6028/jres.121.011}.

\bibitem{Giovangigli1999}
V. Giovangigli,
\emph{Multicomponent Flow Modeling},
Modeling and Simulation in Science, Engineering and Technology,
Birkh\"auser, Boston, 1999.
\href{https://doi.org/10.1007/978-1-4612-1580-6}{doi:10.1007/978-1-4612-1580-6}.

\bibitem{Williams1985}
F. A. Williams,
\emph{Combustion Theory: The Fundamental Theory of Chemically Reacting Flow Systems},
2nd ed., Benjamin/Cummings, 1985.

\bibitem{MayerMayer1940}
J. E. Mayer and M. G. Mayer,
\emph{Statistical Mechanics},
John Wiley \& Sons, New York, 1940.

\bibitem{FriedSouers1996}
L. E. Fried and P. C. Souers,
\emph{BKWC, an empirical BKW parametrization based on cylinder test data},
Propellants, Explosives, Pyrotechnics
\textbf{21} (1996), 215--223.
\href{https://doi.org/10.1002/prep.19960210411}{doi:10.1002/prep.19960210411}.

\bibitem{GiovangigliEntropy2013}
V. Giovangigli and L. Matuszewski,
\emph{Structure of entropies in dissipative multicomponent fluids},
Kinetic and Related Models
\textbf{6} (2013), 373--406.
\href{https://doi.org/10.3934/krm.2013.6.373}{doi:10.3934/krm.2013.6.373}.

\bibitem{GiovangigliMassot1998}
V. Giovangigli and M. Massot,
\emph{Asymptotic stability of equilibrium states for multicomponent reactive flows},
Mathematical Models and Methods in Applied Sciences
\textbf{8} (1998), 251--297.
\href{https://doi.org/10.1142/S0218202598000123}{doi:10.1142/S0218202598000123}.

\bibitem{GiovangigliMassot2004}
V. Giovangigli and M. Massot,
\emph{Entropic structure of multicomponent reactive flows with partial equilibrium reduced chemistry},
Mathematical Methods in the Applied Sciences
\textbf{27} (2004), 739--768.
\href{https://doi.org/10.1002/mma.429}{doi:10.1002/mma.429}.

\bibitem{GiovangigliMatuszewski2012}
V. Giovangigli and L. Matuszewski,
\emph{Supercritical fluid thermodynamics from equations of state},
Physica D: Nonlinear Phenomena
\textbf{241} (2012), 649--670.
\href{https://doi.org/10.1016/j.physd.2011.12.002}{doi:10.1016/j.physd.2011.12.002}.

\bibitem{Kogekar2018}
G. Kogekar, C. Karakaya, G. J. Liskovich,
M. A. Oehlschlaeger, S. C. DeCaluwe, and R. J. Kee,
\emph{Impact of non-ideal behavior on ignition delay and chemical kinetics in high-pressure shock tube reactors},
Combustion and Flame
\textbf{189} (2018), 1--11.
\href{https://doi.org/10.1016/j.combustflame.2017.10.014}{doi:10.1016/j.combustflame.2017.10.014}.

\bibitem{Avanzini2021}
F. Avanzini, E. Penocchio, G. Falasco, and M. Esposito,
\emph{Nonequilibrium thermodynamics of non-ideal chemical reaction networks},
Journal of Chemical Physics
\textbf{154} (2021), 094114.
\href{https://doi.org/10.1063/5.0041225}{doi:10.1063/5.0041225}.

\bibitem{DeDonder1927}
Th. De Donder,
\emph{L'Affinit\'e},
M\'emoires de la Classe des Sciences,
Acad\'emie royale de Belgique,
\textbf{9} (1927), 1--94.

\bibitem{Bauermann2022}
J. Bauermann, S. Laha, P. M. McCall,
F. J\"ulicher, and C. A. Weber,
\emph{Chemical kinetics and mass action in coexisting phases},
Journal of the American Chemical Society
\textbf{144} (2022), 19294--19304.
\href{https://doi.org/10.1021/jacs.2c06265}{doi:10.1021/jacs.2c06265}.

\bibitem{GiovangigliMatuszewski2013}
V. Giovangigli and L. Matuszewski,
\emph{Mathematical modeling of supercritical multicomponent reactive fluids},
Mathematical Models and Methods in Applied Sciences
\textbf{23} (2013), 2193--2251.
\href{https://doi.org/10.1142/S0218202513500309}{doi:10.1142/S0218202513500309}.

\bibitem{NeronSaurel2024}
L. Neron and R. Saurel,
\emph{Revisiting the Becker--Kistiakowsky--Wilson equation of state},
Journal of Computational Physics
\textbf{513} (2024), 113165.
\href{https://doi.org/10.1016/j.jcp.2024.113165}{doi:10.1016/j.jcp.2024.113165}.

\bibitem{PengRobinson1976}
D.-Y. Peng and D. B. Robinson,
\emph{A new two-constant equation of state},
Industrial \& Engineering Chemistry Fundamentals
\textbf{15} (1976), 59--64.
\href{https://doi.org/10.1021/i160057a011}{doi:10.1021/i160057a011}.

\bibitem{Soave1972}
G. Soave,
\emph{Equilibrium constants from a modified Redlich--Kwong equation of state},
Chemical Engineering Science
\textbf{27} (1972), 1197--1203.
\href{https://doi.org/10.1016/0009-2509(72)80096-4}{doi:10.1016/0009-2509(72)80096-4}.

\bibitem{Yong1999}
W.-A. Yong,
\emph{Singular perturbations of first-order hyperbolic systems with stiff source terms},
Journal of Differential Equations
\textbf{155} (1999), 89--132.
\href{https://doi.org/10.1006/jdeq.1998.3584}{doi:10.1006/jdeq.1998.3584}.

\bibitem{Yong2004}
W.-A. Yong,
\emph{Entropy and global existence for hyperbolic balance laws},
Archive for Rational Mechanics and Analysis
\textbf{172} (2004), 247--266.
\href{https://doi.org/10.1007/s00205-003-0304-3}{doi:10.1007/s00205-003-0304-3}.

\bibitem{Yong2008}
W.-A. Yong,
\emph{An interesting class of partial differential equations},
Journal of Mathematical Physics
\textbf{49} (2008), 033503.
\href{https://doi.org/10.1063/1.2884710}{doi:10.1063/1.2884710}.

\bibitem{Zhao2022}
W. Zhao,
\emph{Strictly convex entropy and entropy stable schemes for reactive Euler equations},
Mathematics of Computation
\textbf{91} (2022), 735--760.
\href{https://doi.org/10.1090/mcom/3721}{doi:10.1090/mcom/3721}.

\bibitem{Zhao2023}
W. Zhao,
\emph{On strictly convex entropy functions for the reactive Euler equations},
ESAIM: Mathematical Modelling and Numerical Analysis
\textbf{57} (2023), 2659--2679.
\href{https://doi.org/10.1051/m2an/2023067}{doi:10.1051/m2an/2023067}.

\bibitem{Yong2002}
W.-A. Yong,
\emph{Basic structures of hyperbolic relaxation systems},
Proceedings of the Royal Society of Edinburgh,
Section A: Mathematics
\textbf{132} (2002), 1259--1274.
\href{https://doi.org/10.1017/S0308210502000616}{doi:10.1017/S0308210502000616}.

\bibitem{YongJager2005}
W.-A. Yong and W. J\"ager,
\emph{On hyperbolic relaxation problems},
in \emph{Analysis and Numerics for Conservation Laws},
Springer, 2005, pp. 495--520.
\href{https://doi.org/10.1007/3-540-27907-5_22}{doi:10.1007/3-540-27907-5\_22}.

\bibitem{Yong2012Chemical}
W.-A. Yong,
\emph{Conservation-dissipation structure of chemical reaction systems},
Physical Review E
\textbf{86} (2012), 067101.
\href{https://doi.org/10.1103/PhysRevE.86.067101}{doi:10.1103/PhysRevE.86.067101}.

\bibitem{HuangLiYong2020}
Q. Huang, S. Li, and W.-A. Yong,
\emph{Stability analysis of quadrature-based moment methods for kinetic equations},
SIAM Journal on Applied Mathematics
\textbf{80} (2020), 206--231.
\href{https://doi.org/10.1137/18M1231845}{doi:10.1137/18M1231845}.

\bibitem{MaYong2023}
Z. Ma and W.-A. Yong,
\emph{Nonrelativistic limit of the Euler--HMP$_N$ approximation models arising in radiation hydrodynamics},
Mathematical Methods in the Applied Sciences
\textbf{46} (2023), 13741--13780.
\href{https://doi.org/10.1002/mma.9288}{doi:10.1002/mma.9288}.


\bibitem{RedlichKwong1949}
O. Redlich and J. N. S. Kwong,
\emph{On the thermodynamics of solutions. V. An equation
of state. Fugacities of gaseous solutions},
Chemical Reviews
\textbf{44} (1949), 233--244.
\href{https://doi.org/10.1021/cr60137a013}
{doi:10.1021/cr60137a013}.

\bibitem{CarnahanStarling1969}
N. F. Carnahan and K. E. Starling,
\emph{Equation of state for nonattracting rigid spheres},
The Journal of Chemical Physics
\textbf{51} (1969), 635--636.
\href{https://doi.org/10.1063/1.1672048}
{doi:10.1063/1.1672048}.

\end{thebibliography}
\end{document}